\documentclass[%
reprint,preprintnumbers,
nofootinbib,
amsmath,amssymb,
aps
prl
]{revtex4-1}
\pdfoutput=1
\usepackage{graphicx}
\usepackage[utf8]{inputenc}
\usepackage{flushend,comment}
\usepackage{dcolumn}
\usepackage{bm}
\usepackage[normalem]{ulem}
\usepackage[colorlinks = true,
            linkcolor = blue,
            urlcolor  = blue,
            citecolor = blue,
            anchorcolor = blue]{hyperref}
\usepackage{verbatim}
\usepackage{color,ulem}
\usepackage{amsmath}
\usepackage[english]{babel}

\newcommand{\beq}{\begin{eqnarray}}
\newcommand{\eeq}{\end{eqnarray}}
\def\be{\begin{equation}}
\def\ee{\end{equation}}
\def\bea{\begin{eqnarray}}
\def\eea{\end{eqnarray}}

\definecolor{applegreen}{rgb}{0.55, 0.71, 0.0}

\usepackage[normalem]{ulem}
\usepackage{xcolor}

\begin{document}

\title{Observation of a Space-Glass Time Crystal}

\author{Guoqing Liu$^{1,2}$}
\author{Jimin Bai$^{1,3,4}$}
\author{Matteo Baggioli$^{1,3}$}\email{b.matteo@sjtu.edu.cn}
\author{Jie Zhang$^{1,2,5}$}\email{jiezhang2012@sjtu.edu.cn}

\affiliation{$^{1}$School of Physics and Astronomy, Shanghai Jiao Tong University, Shanghai 200240, China}
\affiliation{$^{2}$Institute of Natural Sciences, Shanghai Jiao Tong University, Shanghai 200240, China}
\affiliation{$^{3}$Wilczek Quantum Center, Shanghai Jiao Tong University, Shanghai 200240, China}
\affiliation{$^{4}$Tsung-Dao Lee Institute, Shanghai Jiao Tong University, Shanghai 201210, China}
\affiliation{$^{5}$State Key Laboratory of Structural Analysis, 
Dalian University of Technology, Dalian 116023, China}

\begin{abstract}
Spacetime crystals are exotic states of matter characterized by the simultaneous spontaneous breaking of spatial and temporal translations, and they have recently been realized experimentally in mesoscopic and macroscopic classical many-body systems. Whether rigidity in space and time must be tied to exact spatiotemporal order remains an open question. Here, we report the experimental observation of a space-glass time crystal: a state of matter that is rigid in both space and time, but has exact translational order only in time. We realize it in a macroscopic quasi-two-dimensional active granular system and show that it is connected to a spacetime crystalline phase by continuously tuning the bidispersity of the granular packing. Our results demonstrate that rigidity and long-range order can be decoupled in spacetime, broadening the classification of nonequilibrium spatiotemporal phases of matter in artificial classical many-body systems.
\end{abstract}

%We realize it in a macroscopic quasi-two-dimensional active granular system and show that it is continuously connected to a continuous spacetime crystalline phase by tuning the bidispersity of the granular packing. 

\maketitle

\textbf{Introduction} -- Space and time have had a turbulent relationship throughout the history of physics. Although relativity unifies them, their fates have often been kept apart. Spontaneous symmetry breaking in many-body systems is a typical example of space and time not getting along. The spontaneous breaking of spatial translations is ubiquitous in nature, in the form of crystalline solids, whose periodic order was first directly observed through X-ray diffraction more than a century ago \cite{friedrich1913interferenz}. By contrast, the spontaneous breaking of time translations was proposed by Wilczek only a little more than a decade ago \cite{FW-PhysRevLett.109.160401}, and was soon shown to be impossible in equilibrium systems with short-range interactions \cite{nozieres2013time,PhysRevLett.111.070402,PhysRevLett.114.251603}.

However, this asymmetry disappears out of equilibrium, where the spontaneous breaking of time translations, known as time crystals, has been achieved in both quantum and classical systems \cite{RevModPhys.95.031001,khemani2019brief}. In an even more striking reconciliation, space and time translations can break together, giving rise to a new phase of matter known as spacetime crystals \cite{PhysRevLett.109.163001,PhysRevLett.120.096401}. Beyond their realization in quantum systems \cite{PhysRevLett.121.185301,PhysRevLett.109.163001,PhysRevLett.126.057201,PhysRevLett.131.221601}, spacetime crystals have recently been observed in mesoscopic and macroscopic classical systems as well \cite{zhao2025space,zhao2026emergent,liu2026three}. This recent development \cite{liu2026three} makes it possible to study the onset of spatiotemporal order in tabletop experiments, using collections of macroscopic particles whose dynamics can be followed with the naked eye.

In crystalline systems, rigidity is intimately tied to the spontaneous breaking of translational symmetry, with phonons emerging as the associated Goldstone modes \cite{anderson1984basic}. Rigidity, however, does not require long-range order, as amorphous solids demonstrate \cite{alexander1998amorphous,yoshino2010emergence}. Extending this picture to the time domain has led to proposals of time glasses \cite{v7x3-qvdl,PhysRevB.103.L180301} and even time liquids \cite{wang2026discrete}, the temporal counterparts of amorphous solids and liquids. Concrete experimental realizations of these phases, however, are still lacking. Moreover, in all spatiotemporal phases realized so far, rigidity in space and time comes together with exact spatiotemporal order. Whether the two can be separated, so that a system is rigid in both space and time but ordered in only one of them, remains an open question.

Here, we propose and experimentally realize \textit{space-glass time crystals}: classical many-body phases of matter with generalized rigidity in both space and time, but with translational order only in time. 

\begin{figure*}[ht]
    \centering
    \includegraphics[width=\linewidth]{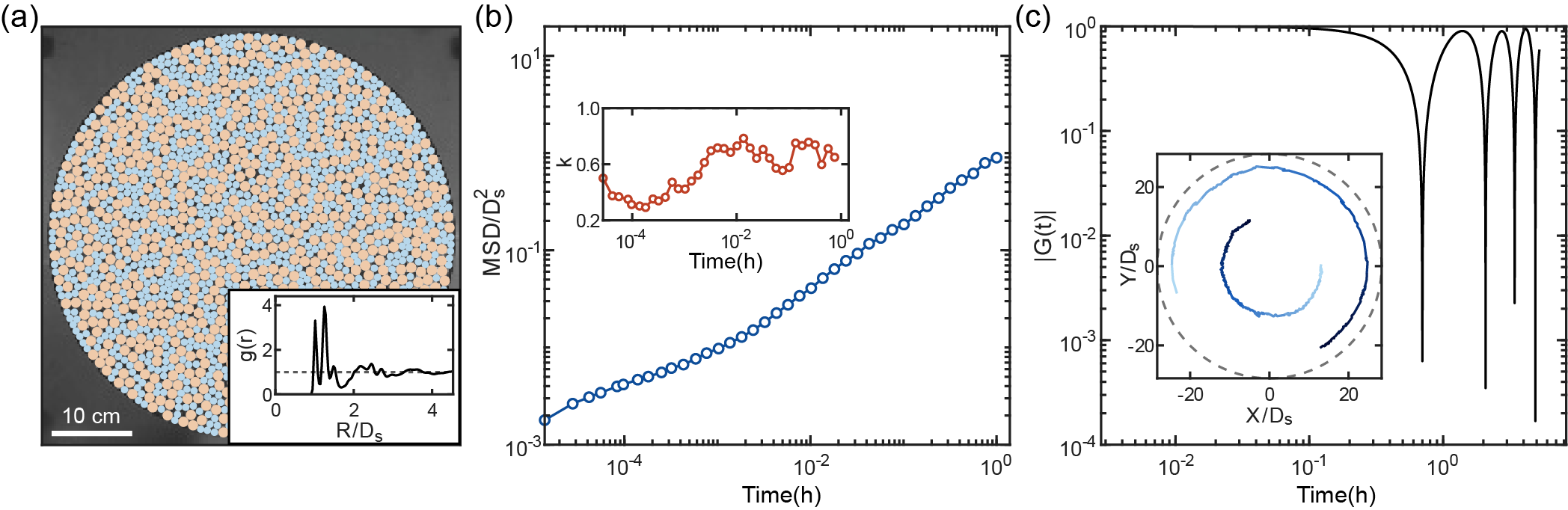}
    \caption{\textbf{A space-glass time crystal.} \textbf{(a)} Snapshot of the bidisperse granular packing at $\varphi=0.835$, with 750 big (orange) and 1075 small (light blue) particles confined in a circular boundary. Inset: pair correlation function $g(r)$, which decays to unity (dashed line) beyond a few particle diameters, signaling the absence of long-range translational order. Here $D_s=0.88$ cm is the diameter of the small particles, and the area ratio between the large and small particles is $2.1$, or equivalently a size ratio of $1.45:1$. \textbf{(b)} Mean square displacement normalized by the squared small-particle diameter, $\mathrm{MSD}/D_s^2$, measured with a flower-shaped boundary that suppresses the global rotation. Inset: local exponent $k(t)=d\log(\mathrm{MSD})/d\log t$, which never reaches the diffusive value $k=1$ even as the elapsed time t reaches up to an hour, indicating subdiffusion and thus caging behavior of the particles. \textbf{(c)} Absolute value of the time correlation function $|G(t)|$, whose envelope stays close to unity over the whole experimental time window while displaying periodic oscillations. Inset: trajectories of two particles, one near the boundary and one near the center, over $\Delta t \approx 2h$, with time running from light to dark blue. The dashed circle marks the system boundary.}
\label{fig:1}
\label{fig:1}
    \label{fig:1}
\end{figure*}

\textbf{Experimental setup} -- The experimental apparatus consists of a square horizontal metal plate driven vertically by an electromagnetic shaker, on which the particles are placed. Each particle is 3D-printed with a ratchet cap supported by six tilted legs evenly distributed along its rim. 

The active force arises from collisions between the particle's legs and the vibrating bottom plate. Owing to the asymmetric leg geometry and noise, the particle's central axis tilts slightly away from the vertical during vibration. Consequently, only a subset of the legs, typically a single leg, is instantaneously propelled upon contact with the bottom plate. This mechanism converts vertical vibrations into translational and rotational motion in the horizontal plane. All six legs are tilted from their respective midaxis planes in the same chiral direction, imparting a consistent chirality to each particle and inducing steady clockwise rotation about its central axis. Although the bottom plate drives all particles simultaneously, each particle independently converts the vertical vibration into horizontal motion through its own chiral geometry. Energy and torque are thus injected at the single-particle level, making each particle a self-driven chiral spinner and the system as a whole an active one~\cite{wd4f-q7kv}.

A circular boundary confines the particles laterally (Fig.~\ref{fig:1}(a), top view), while a glass lid limits their vertical motion. Since the resulting vertical displacements are smaller than the particle size, the system can be regarded as quasi-two-dimensional. Contrary to the unbiased system of \cite{liu2026three}, here chiral particles are used and hence the chirality of the emerging time-crystalline phase is not spontaneously selected. Further details of the experimental setup are given in Ref.~\cite{liu2026three}.\\ 

\textbf{Glassy in space, crystalline in time} -- Figure~\ref{fig:1}(a) shows an image of the experimental system at packing fraction $\varphi= 0.835$, with big and small particles colored in orange and light blue, respectively. The bidisperse packing displays no translational long-range order: the pair correlation function $g(r)$ (inset of Fig.~\ref{fig:1}(a)) decays rapidly to unity beyond the nearest-neighbor shells, reflecting only short-range order. The static structure factor $S(q)$, reported in \textit{End Matter}, further shows the absence of both translational and orientational order, ruling out a crystalline structure. 

To establish that the system is, in space, an amorphous solid with glassy dynamics, we suppress the global rotation by replacing the circular boundary with a flower-shaped one, as done in \cite{doi:10.1073/pnas.2510873123}. The corresponding mean square displacement (MSD) is shown in Fig.~\ref{fig:1}(b). The MSD, normalized by the squared diameter of the small particles $D_s^2$, remains below $\approx 1\,D_s^2$ over five decades in time, so that particles never move out of their respective cages surrounded by their neighboring particles during the hour-long experimental recording. The local exponent $k(t)=d\log (\mathrm{MSD})/d\log t$ (inset of Fig.~\ref{fig:1}(b)) shows a minimum $k\approx 0.3$ at short times, then plateaus at $k\approx 0.7$ without ever reaching the diffusive value $k=1$, signaling the caging of particles by their neighbors. The single-particle dynamics therefore exhibit clear glassy features, supporting the amorphous nature of the system in space.

Having established the glassy nature of the system in the space domain, we now show the emergence of long-range translational order in the time domain. After a transient regime, the entire amorphous structure starts rotating counterclockwise as a rigid body with a high degree of coherence. This periodic motion persists for up to $7$ hours (see Supplemental Video {\textit{1}}). The inset of Fig.~\ref{fig:1}(c) displays the trajectories of two randomly chosen particles, one near and one far from the boundary, over a time window $\Delta t \approx 2h$, with time encoded from light to dark blue. Both trajectories trace circles of constant radius to high accuracy. To quantify long-range temporal order, we compute the time correlation function

\begin{equation}
    G(t)\equiv \langle y_i(t_0+t)\,y_j(t_0)\rangle - \langle y_i(t_0+t) \rangle \langle y_j(t_0) \rangle_{t_0,(i,j)} ,
\end{equation}
where $y_i$ is the $Y$ coordinate of the $i$-th particle, rescaled to the interval $[-1,1]$ for each trajectory, and $t_0$ is an arbitrary time origin. The ensemble average $\langle \cdot \rangle$ runs over all particle pairs $(i,j)$ and over independent time origins $t_0$.

$G(t)$ displays two key features. First, its envelope does not decay over the entire experimentally accessible time window, which exceeds $7$ hours. Second, its oscillations in log-log scale reveal a well-defined periodicity, which is also visible in the power spectrum of the time evolution reported in \textit{End Matter}. Together, these features demonstrate long-range temporal order and identify this state as a time crystal.

Taken together, these results show that our experimental setup realizes a space-glass time crystal: a classical many-body phase of matter that is rigid in both space and time, yet ordered and periodic only in time. We note that the external vibration is perpendicular to the two-dimensional plane of motion, and that its frequency is much higher than that of the emergent periodic motion: the shaker operates at $100\,\mathrm{Hz}$, while the global rotation has a period of about $3\,\mathrm{h}$, corresponding to a frequency of roughly $10^{-4}\,\mathrm{Hz}$. On the timescale of the rotation, the vibration therefore acts as a steady, time-independent energy input, and the emergent periodic motion spontaneously breaks continuous time-translation symmetry. Our system is thus a continuous, rather than discrete, time crystal.

\begin{figure}
    \centering
    \includegraphics[width=\linewidth]{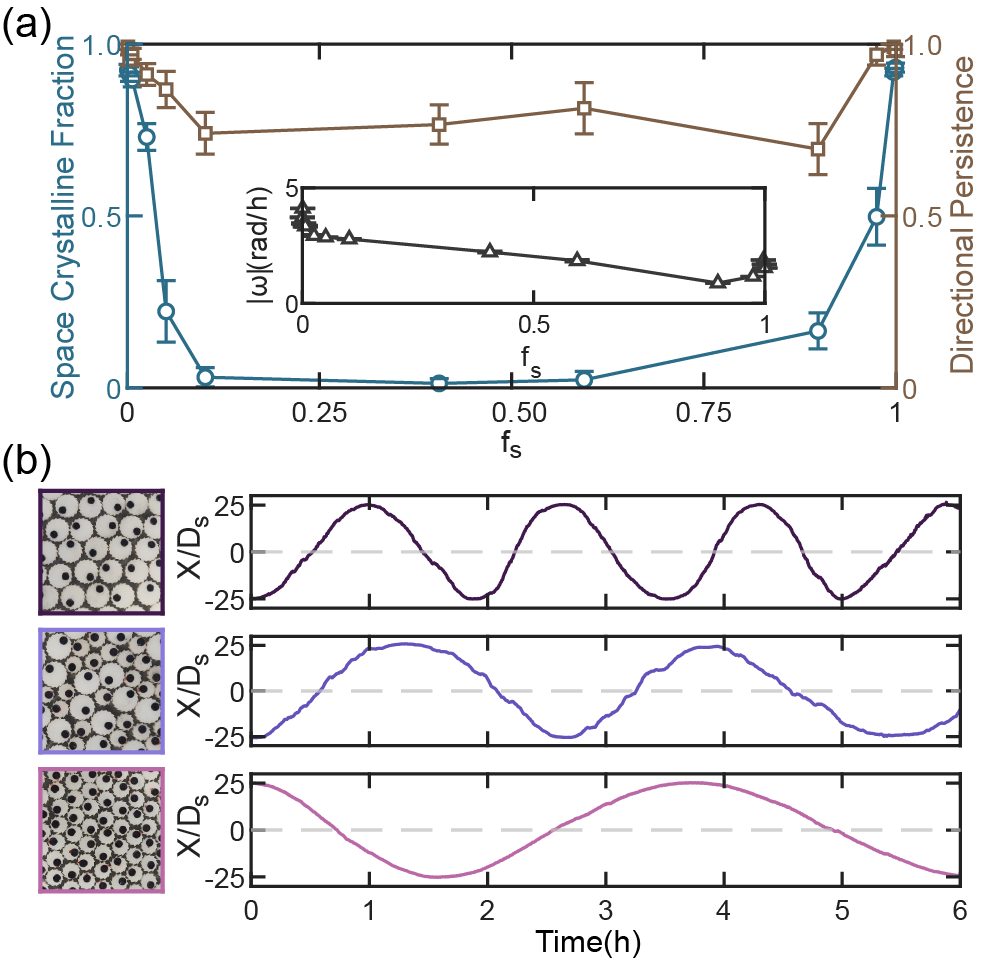}
  \caption{\textbf{From spacetime crystal to space-glass time crystal.} \textbf{(a)} Spatial crystalline fraction (blue circles, left axis) and directional persistence (orange squares, right axis) as functions of the small-particle area fraction $f_s$. The inset shows the value of the angular velocity $|\omega|$ as a function of $f_s$. \textbf{(b)} Snapshots of the packing (left) and time evolution of the $x$ coordinate of a representative particle (right) for $f_s=0$, $0.41$ and $1$ (from top to bottom).}
\label{fig:2}
    \label{fig:2}
\end{figure}

\textbf{From spacetime crystal to space-glass time crystal} -- The same experimental setup with monodisperse granular disks realizes a macroscopic continuous spacetime crystal~\cite{liu2026three}. Tuning the degree of bidispersity therefore lets us interpolate continuously between a spacetime crystal and a space-glass time crystal, destroying spatial order while preserving temporal order. We take as the control parameter the small-particle area fraction $f_s = A_s/(A_s + A_\ell)$, where $A_s$ and $A_\ell$ are the total areas of the small and large particles, respectively. The limits $f_s = 0$ and $f_s = 1$ correspond to triangular crystals of big and small particles, respectively, while $f_s = 0.5$ corresponds to equal total areas of big and small disks (equal numbers correspond to $f_s \approx 0.32$, given the area ratio of 2.1).

To characterize spatiotemporal order as a function of $f_s$, we introduce below two order parameters. Spatial order is characterized by the space-crystalline fraction (or simply space fraction), which quantifies the sharpness of the Bragg peaks in Fourier space. It is based on the fraction of the angularly resolved structure factor contained within the first six Bragg-peak windows,
\begin{equation}
\label{eq:bragg-fraction}
f_{\mathrm{Bragg}} =
\frac{\displaystyle\sum_{i=1}^{6}
\int_{\theta_{pi}-l_W}^{\theta_{pi}+l_W} S(q_\theta)\,dq_\theta}
{\displaystyle\int_0^{2\pi} S(q_\theta)\,dq_\theta},
\end{equation}
where $\theta_{pi}$ is the angular position of peak $i$ and $l_W$ is the window half-width. 

Temporal order, on the other hand, is characterized by the directional persistence, which quantifies the directional coherence of particle motion in the co-rotating frame:
\begin{equation}
\label{eq:directional-persistence}
P(\Delta t)=\left\langle
\cos\!\left[\theta_i(t_0+\Delta t)-\theta_i(t_0)\right]
\right\rangle_{t_0,i},
\end{equation}
where $\theta_i(t)$ is the angle between the velocity of particle $i$ and the local tangent, and $\langle \cdot \rangle$ denotes an average over time origins $t_0$ and particles $i$. By definition, \(P=1\) for solid-body rotation, whereas \(P\) approaches zero as particle motion becomes increasingly random. For each $f_s$, we evaluate $P$ at the lag $\Delta t=t^*$ at which the total mean-squared displacement first reaches $\mathrm{MSD}(t^*)=2.5\,D_s^2$, where $D_s$ is the diameter of the small particles.

The top panel of Fig.~\ref{fig:2} shows the spatial crystalline fraction and the directional persistence as functions of $f_s$. The spatial crystalline fraction drops rapidly away from the ideal limits $f_s=0,1$ and remains close to zero over the whole window $0.1<f_s<0.8$. Crystalline order in space is thus lost as soon as the packing becomes appreciably bidisperse, and an amorphous structure takes over. In contrast, the directional persistence decreases only mildly, from $1$ to $\approx 0.8$, and is nearly independent of $f_s$ in the same window. Spatial disorder therefore reduces global temporal order by only about $20\%$, without destroying it.

The bottom panel of Fig.~\ref{fig:2} displays representative particle trajectories for $f_s=0$, $0.41$ and $1$ (from top to bottom). In the two crystalline samples, the motion is periodic to high accuracy. Remarkably, even at maximal bidispersity, where spatial order is completely absent, the trajectory remains periodic to good accuracy. It shows only intermittent, noisy deviations, which can be viewed as ``time defects'' in an otherwise temporally ordered medium.

As visible from the trajectories in Fig.~\ref{fig:2}(b), the period of the time-crystalline motion depends on $f_s$. The corresponding angular velocity $|\omega|$, inset of Fig.~\ref{fig:2}(a), decreases with $f_s$ up to $f_s\approx 0.9$ and partially recovers as the small-particle crystal is approached ($f_s\to 1$). Here $|\omega| = 2\pi/T$, where $T$ is the period of one full revolution about the center of the system. We attribute this behavior to changes in the effective system size, both in terms of particle number and structural order, as well as to quantitative differences in the dynamical properties of small and large particles. Specifically, given an area ratio of 2.1 between the large and small particles, replacing large particles ($f_s=0$) with small ones ($f_s=1$) at fixed packing fraction increases the particle number by a factor of $\approx 2.1$, and hence the reduced system size $R_{\rm eff}=R_{\rm sys}/D$ by a factor of $\approx 1.45$. Consistent with this interpretation, in both monodisperse systems the rotation slows down as $R_{\rm eff}$ increases, following power laws with distinct exponents that reflect quantitative differences in the dynamics of small and large particles (see \textit{End Matter}). Furthermore, near either monodisperse limit, enhanced structural order may strengthen interparticle coupling, thereby accounting for the partial recovery of $|\omega|$.

\textbf{Discussion} -- Our results show that the breaking of spatial and temporal translation symmetry can be fully decoupled: spatial order is destroyed by bidispersity, while temporal order survives almost intact. This distinguishes the space-glass time crystal from the spacetime crystal and identifies it as a distinct classical phase of matter. More broadly, it fills one entry of a classification in which matter can be crystalline or glassy independently in space and in time. This raises the natural question of whether the opposite combination, a crystal in space that is a glass in time, can be realized in a similar setup.

Several questions remain open. First, the physical origin of this spatiotemporal order is still to be understood. Molecular dynamics simulations will be essential to identify the key ingredients responsible for the emergent rigid rotation. Second, the nature of the time defects observed at large bidispersity deserves a dedicated analysis, both to clarify their microscopic origin and to understand their role in a temporally ordered medium (see, e.g., \cite{cjcz-6v6d,PhysRevLett.126.020602,PhysRevLett.131.056502,zhao2025space,zhao2026emergent,collura2022discrete}). Third, it is natural to ask whether this phase can be observed in other experimental systems, such as driven colloids, dusty plasmas or other active matter platforms, including living systems.

Finally, our setup provides a macroscopic and tunable classical platform to study how disorder affects temporal order, with time defects offering a direct experimental observable.

\textbf{Acknowledgments} -- We thank H.~Watanabe and Z.~Cai for useful discussions. JB and MB acknowledge the support of the Shanghai Municipal Science and Technology Major Project (Grant No.2019SHZDZX01). MB is sponsored by the Natural Science Foundation of Shanghai. JB is supported by the T.D. Lee scholarship. GL and JZ acknowledge the support of the NSFC (Nos. 12534008, 11974238, and 12274291) and also the support of the Innovation Program of Shanghai Municipal Education Commission under No. 2021-01-07-00-02-E00138.

\bibliographystyle{apsrev4-1}
\bibliography{Refs1}

@article{FW-PhysRevLett.109.160401,
  title = {Quantum Time Crystals},
  author = {Wilczek, Frank},
  journal = {Phys. Rev. Lett.},
  volume = {109},
  issue = {16},
  pages = {160401},
  numpages = {5},
  year = {2012},
  month = {Oct},
  publisher = {American Physical Society},
  doi = {10.1103/PhysRevLett.109.160401},
  url = {https://link.aps.org/doi/10.1103/PhysRevLett.109.160401}
}

@article{friedrich1913interferenz,
  author  = {Friedrich, W. and Knipping, P. and Laue, M.},
  title   = {Interferenzerscheinungen bei R{\"o}ntgenstrahlen},
  journal = {Annalen der Physik},
  volume  = {346},
  number  = {10},
  pages   = {971--988},
  year    = {1913},
  doi     = {10.1002/andp.19133461004}
}

@article{PhysRevLett.120.096401,
  title = {Space-Time Crystal and Space-Time Group},
  author = {Xu, Shenglong and Wu, Congjun},
  journal = {Phys. Rev. Lett.},
  volume = {120},
  issue = {9},
  pages = {096401},
  numpages = {6},
  year = {2018},
  month = {Feb},
  publisher = {American Physical Society},
  doi = {10.1103/PhysRevLett.120.096401},
  url = {https://link.aps.org/doi/10.1103/PhysRevLett.120.096401}
}

@article{collura2022discrete,
  title={Discrete time-crystalline response stabilized by domain-wall confinement},
  author={Collura, Mario and De Luca, Andrea and Rossini, Davide and Lerose, Alessio},
  journal={Physical Review X},
  volume={12},
  number={3},
  pages={031037},
  year={2022},
  publisher={APS}
}

@article{cjcz-6v6d,
  title = {Time-crystalline solitons and their stochastic dynamics in a driven-dissipative ${\ensuremath{\phi}}^{4}$ model},
  author = {Luo, Xingdong and Chen, Zhizhen},
  journal = {Phys. Rev. B},
  volume = {113},
  issue = {10},
  pages = {104311},
  numpages = {8},
  year = {2026},
  month = {Mar},
  publisher = {American Physical Society},
  doi = {10.1103/cjcz-6v6d},
  url = {https://link.aps.org/doi/10.1103/cjcz-6v6d}
}

@article{wd4f-q7kv,
  title = {Colloquium: What do we mean by `active matter'?},
  author = {te Vrugt, Michael and Liebchen, Benno and Cates, Michael E.},
  journal = {Rev. Mod. Phys.},
  volume = {98},
  issue = {3},
  pages = {031001},
  numpages = {30},
  year = {2026},
  month = {Jul},
  publisher = {American Physical Society},
  doi = {10.1103/wd4f-q7kv},
  url = {https://link.aps.org/doi/10.1103/wd4f-q7kv}
}

@article{PhysRevLett.126.020602,
  title = {Dynamical Transitions and Critical Behavior between Discrete Time Crystal Phases},
  author = {Yang, Xiaoqin and Cai, Zi},
  journal = {Phys. Rev. Lett.},
  volume = {126},
  issue = {2},
  pages = {020602},
  numpages = {6},
  year = {2021},
  month = {Jan},
  publisher = {American Physical Society},
  doi = {10.1103/PhysRevLett.126.020602},
  url = {https://link.aps.org/doi/10.1103/PhysRevLett.126.020602}
}

@article{PhysRevLett.131.056502,
  title = {Prethermal Time-Crystalline Spin Ice and Monopole Confinement in a Driven Magnet},
  author = {Yue, Mingxi and Cai, Zi},
  journal = {Phys. Rev. Lett.},
  volume = {131},
  issue = {5},
  pages = {056502},
  numpages = {6},
  year = {2023},
  month = {Aug},
  publisher = {American Physical Society},
  doi = {10.1103/PhysRevLett.131.056502},
  url = {https://link.aps.org/doi/10.1103/PhysRevLett.131.056502}
}

@article{liu2026three,
  title={Three-stage melting of a macroscopic continuous spacetime crystal},
  author={Liu, Guoqing and Bai, Jimin and Baggioli, Matteo and Zhang, Jie},
  journal={Proceedings of the National Academy of Sciences},
  volume={123},
  number={27},
  pages={e2613063123},
  year={2026},
  publisher={National Academy of Sciences}
}

@article{zhao2025space,
  title={Space-time crystals from particle-like topological solitons},
  author={Zhao, Hanqing and Smalyukh, Ivan I},
  journal={Nature Materials},
  volume={24},
  number={11},
  pages={1802--1811},
  year={2025},
  publisher={Nature Publishing Group UK, London}
}

@article{
doi:10.1073/pnas.2510873123,
author = {Zihan Zheng  and Cunyuan Jiang  and Yangrui Chen  and Matteo Baggioli  and Jie Zhang },
title = {Topological signatures of collective dynamics and turbulent-like energy cascades in apolar active granular matter},
journal = {Proceedings of the National Academy of Sciences},
volume = {123},
number = {6},
pages = {e2510873123},
year = {2026},
doi = {10.1073/pnas.2510873123}}

@article{zhao2026emergent,
  title={Emergent discrete space-time crystal of Majorana-like quasiparticles in chiral liquid crystals},
  author={Zhao, Hanqing and Zhang, Rui and Smalyukh, Ivan I},
  journal={Nature Communications},
  volume={17},
  number={1},
  pages={4376},
  year={2026},
  publisher={Nature Publishing Group UK, London}
}

@article{alexander1998amorphous,
  author  = {Alexander, Shlomo},
  title   = {Amorphous solids: their structure, lattice dynamics and elasticity},
  journal = {Physics Reports},
  volume  = {296},
  number  = {2--4},
  pages   = {65--236},
  year    = {1998},
  doi     = {10.1016/S0370-1573(97)00069-0}
}

@article{PhysRevLett.131.221601,
  title = {Holographic Dissipative Spacetime Supersolids},
  author = {Yang, Peng and Baggioli, Matteo and Cai, Zi and Tian, Yu and Zhang, Hongbao},
  journal = {Phys. Rev. Lett.},
  volume = {131},
  issue = {22},
  pages = {221601},
  numpages = {6},
  year = {2023},
  month = {Nov},
  publisher = {American Physical Society},
  doi = {10.1103/PhysRevLett.131.221601},
  url = {https://link.aps.org/doi/10.1103/PhysRevLett.131.221601}
}

@article{yoshino2010emergence,
  author  = {Yoshino, Hajime and M{\'e}zard, Marc},
  title   = {Emergence of Rigidity at the Structural Glass Transition: A First-Principles Computation},
  journal = {Physical Review Letters},
  volume  = {105},
  number  = {1},
  pages   = {015504},
  year    = {2010},
  doi     = {10.1103/PhysRevLett.105.015504}
}

@article{khemani2019brief,
  title={A brief history of time crystals},
  author={Khemani, Vedika and Moessner, Roderich and Sondhi, SL},
  journal={arXiv preprint arXiv:1910.10745},
  year={2019}
}

@article{RevModPhys.95.031001,
  title = {Colloquium: Quantum and classical discrete time crystals},
  author = {Zaletel, Michael P. and Lukin, Mikhail and Monroe, Christopher and Nayak, Chetan and Wilczek, Frank and Yao, Norman Y.},
  journal = {Rev. Mod. Phys.},
  volume = {95},
  issue = {3},
  pages = {031001},
  numpages = {34},
  year = {2023},
  month = {Jul},
  publisher = {American Physical Society},
  doi = {10.1103/RevModPhys.95.031001},
  url = {https://link.aps.org/doi/10.1103/RevModPhys.95.031001}
}

@article{nozieres2013time,
  title={Time crystals: Can diamagnetic currents drive a charge density wave into rotation?},
  author={Nozi{\`e}res, Philippe},
  journal={Europhysics Letters},
  volume={103},
  number={5},
  pages={57008},
  year={2013},
  publisher={IOP Publishing}
}

@article{PhysRevLett.111.070402,
  title = {Impossibility of Spontaneously Rotating Time Crystals: A No-Go Theorem},
  author = {Bruno, Patrick},
  journal = {Phys. Rev. Lett.},
  volume = {111},
  issue = {7},
  pages = {070402},
  numpages = {5},
  year = {2013},
  month = {Aug},
  publisher = {American Physical Society},
  doi = {10.1103/PhysRevLett.111.070402},
  url = {https://link.aps.org/doi/10.1103/PhysRevLett.111.070402}
}

@article{PhysRevLett.114.251603,
  title = {Absence of Quantum Time Crystals},
  author = {Watanabe, Haruki and Oshikawa, Masaki},
  journal = {Phys. Rev. Lett.},
  volume = {114},
  issue = {25},
  pages = {251603},
  numpages = {5},
  year = {2015},
  month = {Jun},
  publisher = {American Physical Society},
  doi = {10.1103/PhysRevLett.114.251603},
  url = {https://link.aps.org/doi/10.1103/PhysRevLett.114.251603}
}

@book{anderson1984basic,
  title={Basic Notions Of Condensed Matter Physics},
  author={Anderson, W.},
  isbn={9780805302202},
  lccn={lc83015665},
  series={Basic Notions of Condensed Matter Physics Series},
  url={https://books.google.com/books?id=-QRBAQAAIAAJ},
  year={1984},
  publisher={Basic Books}
}

@article{PhysRevLett.121.185301,
  title = {Observation of a Space-Time Crystal in a Superfluid Quantum Gas},
  author = {Smits, J. and Liao, L. and Stoof, H. T. C. and van der Straten, P.},
  journal = {Phys. Rev. Lett.},
  volume = {121},
  issue = {18},
  pages = {185301},
  numpages = {5},
  year = {2018},
  month = {Oct},
  publisher = {American Physical Society},
  doi = {10.1103/PhysRevLett.121.185301},
  url = {https://link.aps.org/doi/10.1103/PhysRevLett.121.185301}
}

@article{wang2026discrete,
  title={Discrete time liquids},
  author={Wang, Zuo and Schindler, Paul M and Bukov, Marin and Michael, Marios H},
  journal={arXiv preprint arXiv:2610.30266},
  year={2026}
}

@article{v7x3-qvdl,
  title = {Time glasses: Symmetry-broken chaotic phase with a finite gap},
  author = {Haga, Taiki},
  journal = {Phys. Rev. Res.},
  volume = {8},
  issue = {1},
  pages = {013257},
  numpages = {33},
  year = {2026},
  month = {Mar},
  publisher = {American Physical Society},
  doi = {10.1103/v7x3-qvdl},
  url = {https://link.aps.org/doi/10.1103/v7x3-qvdl}
}

@article{PhysRevB.103.L180301,
  title = {Time glass: A fractional calculus approach},
  author = {Verstraten, R. C. and Ozela, R. F. and Morais Smith, C.},
  journal = {Phys. Rev. B},
  volume = {103},
  issue = {18},
  pages = {L180301},
  numpages = {6},
  year = {2021},
  month = {May},
  publisher = {American Physical Society},
  doi = {10.1103/PhysRevB.103.L180301},
  url = {https://link.aps.org/doi/10.1103/PhysRevB.103.L180301}
}

@article{PhysRevLett.109.163001,
  title = {Space-Time Crystals of Trapped Ions},
  author = {Li, Tongcang and Gong, Zhe-Xuan and Yin, Zhang-Qi and Quan, H. T. and Yin, Xiaobo and Zhang, Peng and Duan, L.-M. and Zhang, Xiang},
  journal = {Phys. Rev. Lett.},
  volume = {109},
  issue = {16},
  pages = {163001},
  numpages = {5},
  year = {2012},
  month = {Oct},
  publisher = {American Physical Society},
  doi = {10.1103/PhysRevLett.109.163001},
  url = {https://link.aps.org/doi/10.1103/PhysRevLett.109.163001}
}

@article{PhysRevLett.126.057201,
  title = {Real-Space Observation of Magnon Interaction with Driven Space-Time Crystals},
  author = {Tr\"ager, Nick and Gruszecki, Pawe\l{} and Lisiecki, Filip and Gro\ss{}, Felix and F\"orster, Johannes and Weigand, Markus and G\l{}owi\ifmmode \acute{n}\else \'{n}\fi{}ski, Hubert and Ku\ifmmode \acute{s}\else \'{s}\fi{}wik, Piotr and Dubowik, Janusz and Sch\"utz, Gisela and Krawczyk, Maciej and Gr\"afe, Joachim},
  journal = {Phys. Rev. Lett.},
  volume = {126},
  issue = {5},
  pages = {057201},
  numpages = {6},
  year = {2021},
  month = {Feb},
  publisher = {American Physical Society},
  doi = {10.1103/PhysRevLett.126.057201},
  url = {https://link.aps.org/doi/10.1103/PhysRevLett.126.057201}
}

\section*{End Matter}\label{end}

\textit{Appendix A: Order in time, disorder in space} -- We define the power spectrum of the particle trajectories projected onto the $y$-axis. For a given trajectory $y(t)$ within a time window $T_W$, the power spectrum is defined as the squared modulus of its discrete Fourier transform, normalized by $T_W$,
\begin{equation}
  \mathcal{S}(f) = \frac{1}{T_W} \left| \sum_{t} y(t)\, e^{-2\pi i f t} \right|^2 .
\end{equation}
The dominant oscillation frequency $f_p$ corresponds to the main peak of $\mathcal{S}(f)$.

In addition, we consider the static structure factor,
\begin{equation}
  S(\mathbf{q}) = \frac{1}{N}\left\langle \left| \sum_{j=1}^{N} e^{-i\mathbf{q}\cdot\mathbf{r}_j(t)} \right|^2 \right\rangle_t ,
\end{equation}
where $\mathbf{r}_j(t)$ is the position of particle $j$ at time $t$, $N$ is the number of particles, and $\langle \cdot \rangle_t$ denotes an average over snapshots.

\begin{figure}[h]
    \centering
    \includegraphics[width=\linewidth]{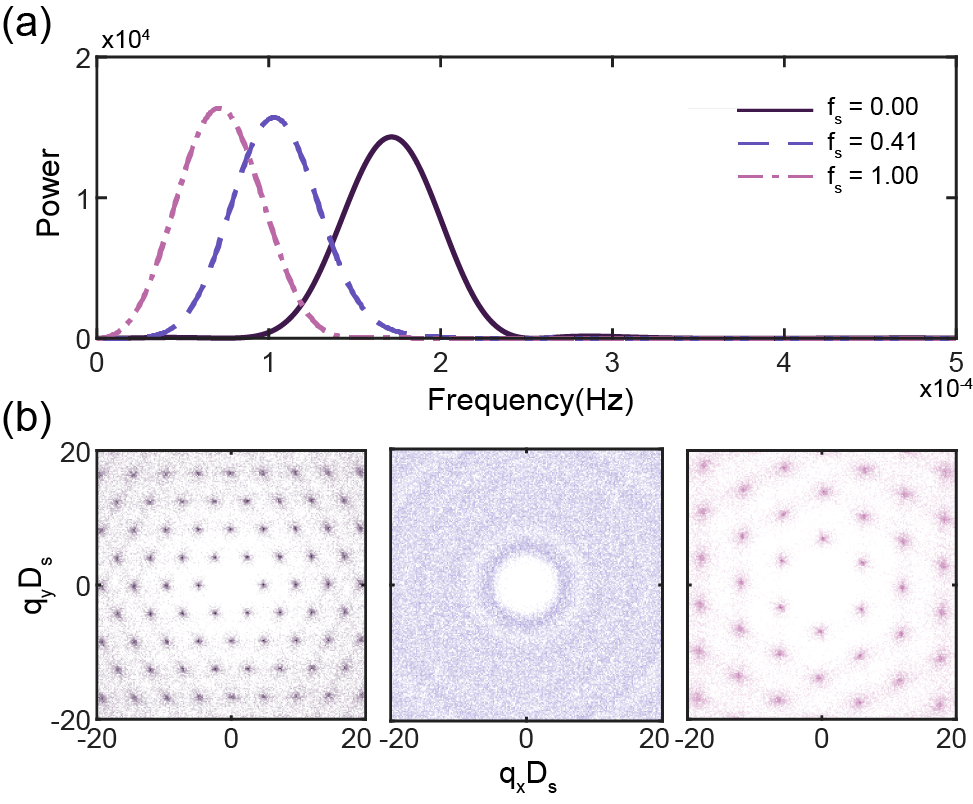}
    \caption{\textbf{Spatial structure and temporal periodicity of the experimental system across bidispersity.} \textbf{(a)} Power spectrum $\mathcal{S}(f)$ of the particle trajectories projected onto the $y$-axis for $f_s = 0.00$, $0.41$ and $1.00$. \textbf{(b)} Static structure factor $S(\mathbf{q})$ in the $(q_x,q_y)$ plane for $f_s = 0.00$, $0.41$ and $1.00$, from left to right.}
    \label{fig:sm_Power_sk}
\end{figure}

Figure~\ref{fig:sm_Power_sk}(a) shows the power spectrum $\mathcal{S}(f)$ for three degrees of bidispersity spanning the full range of $f_s$. In all cases, $\mathcal{S}(f)$ displays a well-defined peak, located at $f_p \approx 1.7\times10^{-4}$, $1.0\times10^{-4}$ and $7.1\times10^{-5}\,\mathrm{Hz}$ for $f_s = 0$, $0.41$ and $1$, respectively, corresponding to rotation periods $T=1/f_p \approx 1.6$, $2.8$ and $3.9\,\mathrm{h}$. This is consistent with the time-crystalline order reported in Fig.~\ref{fig:1}(c) of the main text.

Figure~\ref{fig:sm_Power_sk}(b) shows the static structure factor $S(\mathbf{q})$ for the same three systems. As expected, the monodisperse limits $f_s=0$ and $f_s=1$ display sharp Bragg peaks, reflecting their crystalline lattice structure. In contrast, no sharp Bragg peaks appear for $f_s=0.41$, confirming that this system is spatially amorphous, as anticipated in Fig.~\ref{fig:1}(a) of the main text.

In summary, while the two monodisperse limits $f_s=0$ and $f_s=1$ are spacetime crystals, the bidisperse system is a space-glass time crystal.

\textit{Appendix B: Dependence on system size} -- To study how the time-crystalline state depends on system size, we define the reduced system size $R_{\mathrm{eff}} = R_{\mathrm{sys}}/D_i$, where $R_{\mathrm{sys}}$ is the radius of the system and $D_i$ is the particle diameter ($D_b$ or $D_s$).

\begin{figure}[h]
    \centering
    \includegraphics[width=0.8\linewidth]{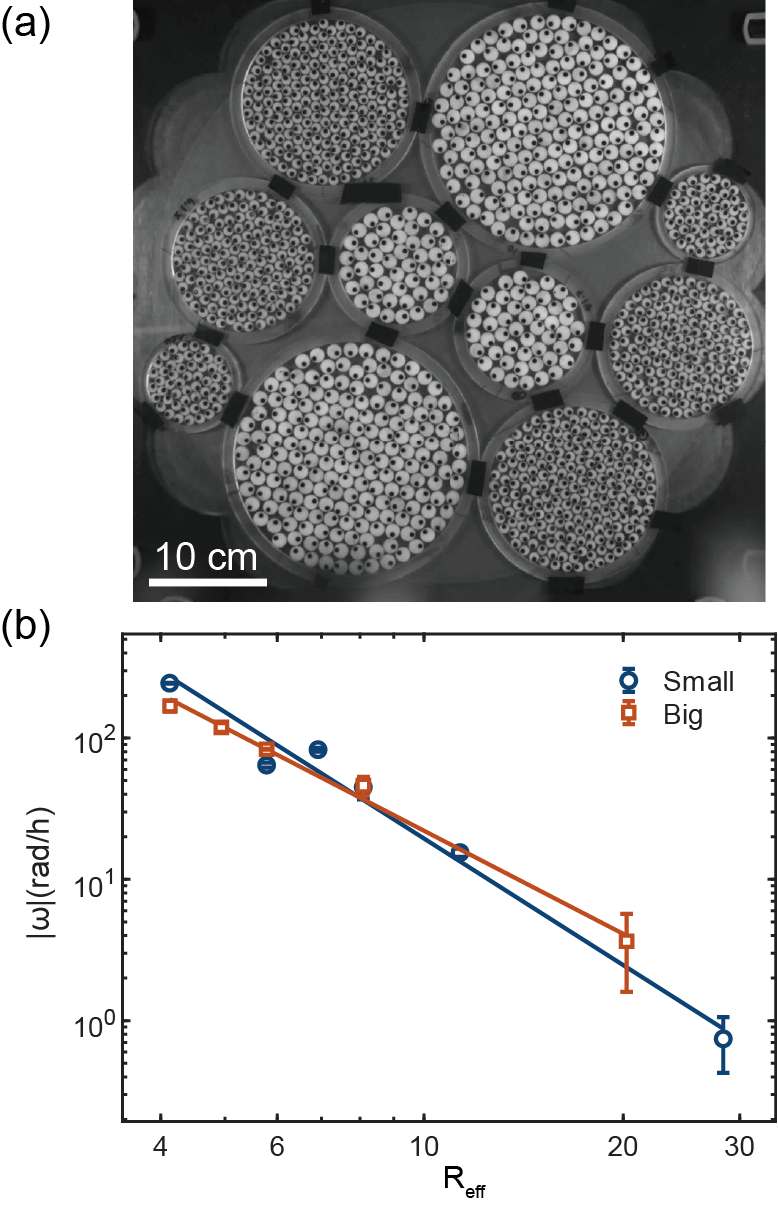}
    \caption{\textbf{Finite-size analysis.} \textbf{(a)}Snapshot of the monodisperse granular packing at $\varphi=0.784$, with different system sizes. Large particles are shown in white and small particles in gray. \textbf{(b)}Magnitude of the collective angular velocity $|\omega|$ as a function of the reduced system size $R_{\mathrm{eff}}$ for monodisperse systems of large and small particles at the packing fraction of $0.784$. Solid lines are power-law fits, with exponents $-2.42$ and $-2.98$ for the large- and small-particle systems, respectively.}
    \label{fig:sm_R_vs_w}
\end{figure}

To investigate finite-size effects, we vary the system size, characterized by the effective radius or, equivalently, the total particle number. We choose a packing fraction of $0.784$ rather than $0.835$ to accommodate all system sizes studied. In circular geometries, the geometric incompatibility between the triangular lattice and the circular boundary inevitably induces disorder near the wall, which is most pronounced in our smallest system ($N=49$), as illustrated in Fig.~\ref{fig:sm_R_vs_w}(a). This boundary-induced disorder lowers the packing fraction. Moreover, adding just two particles to this system would increase the packing fraction by approximately $0.05$. We therefore adopt $\phi=0.784$ for all finite-size experiments.
Figure~\ref{fig:sm_R_vs_w} (b)shows the magnitude of the rigid-body angular velocity $|\omega|$ as a function of $R_{\mathrm{eff}}$ for monodisperse systems of small (blue symbols) and large (red symbols) particles. 

In both cases, $|\omega|$ decreases monotonically with system size, approximately following a power law $|\omega| \propto R_{\mathrm{eff}}^{-\alpha}$, with $\alpha \approx 2.42$ for large particles and $\alpha \approx 2.98$ for small particles. In other words, the larger the system, the slower the global rotation.

Intuitively, this trend could be rationalized by a simple torque balance. Since internal chiral torques cancel in the bulk, the net driving torque originates at the boundary, where the spinning particles convert their self-rotation into tangential forces against the wall. The number of boundary particles scales as $R_{\mathrm{eff}}$, and each acts with a lever arm $\propto R_{\mathrm{eff}}$, giving $\tau_{\mathrm{drive}} \propto R_{\mathrm{eff}}^2$. This torque is balanced by the frictional dissipation acting on the whole rigidly rotating packing: all $N \propto R_{\mathrm{eff}}^2$ particles experience a friction force $\propto |\omega| R_{\mathrm{eff}}$ with a lever arm $\propto R_{\mathrm{eff}}$, so that $\tau_{\mathrm{diss}} \propto |\omega| R_{\mathrm{eff}}^4$. Balancing the two yields $|\omega| \propto R_{\mathrm{eff}}^{-2}$. The steeper decay observed experimentally suggests that either the effective driving torque grows more slowly than this estimate or the friction is sublinear in velocity, a point that deserves further investigation.

An alternative heuristic connects this scaling to single-particle dynamics. Irrespective of whether the system is crystalline ($f_s=0$ or $f_s=1$) or glassy ($f_s=0.41$), the particle motion is subdiffusive, with $\mathrm{MSD}\sim t^{\gamma}$ and $\gamma\approx0.7\pm0.1$~\cite{liu2026three, doi:10.1073/pnas.2510873123}. If the rotation period were set by the time required for particles to explore a region of linear size $R_{\mathrm{eff}}$, i.e., $R_{\mathrm{eff}}^2\sim t^{\gamma}$, one would obtain $|\omega|\sim R_{\mathrm{eff}}^{-2/\gamma}$, with $2/\gamma$ in the range $2.5$--$3.3$. This range is compatible with the measured exponents. However, this argument relates the coherent rigid-body rotation to the incoherent single-particle fluctuations, and it predicts the same exponent for both particle sizes, so its physical basis remains unclear. Discriminating between this scenario and the torque-balance argument above, and identifying the underlying mechanism, will require further tests, such as measurements of $|\omega|$ at varying driving amplitude and of the size dependence of $\gamma$.

\end{document}